\documentclass[reprint,superscriptaddress,nofootinbib,amsmath,amssymb,aps,prl]{revtex4-2}

\usepackage{tikz-cd}

\usepackage{graphicx}
\usepackage{bm}

\usepackage{float}
\usepackage{xcolor}
\usepackage{amsthm}

\newcommand{\op}[1]{\boldsymbol{#1}}
\newcommand{\beq}{\begin{eqnarray}}
\newcommand{\eeq}{\end{eqnarray}}
\usepackage{amsmath,amssymb,amsfonts,bbm,bm}
\usepackage{mathrsfs,mathtools}
\usepackage{tikz}
\usepackage{tikz-cd}
\usepackage[
  unicode=true,
  colorlinks=true,
  linkcolor=purple,
  citecolor=purple,
  urlcolor=purple,
  breaklinks=true
]{hyperref}

\tikzset{
    stripboundary/.style={blue,thick},
    stripdefect/.style={red,thick},
    stripjunction/.style={circle,fill=red,inner sep=1.2pt}
}

\usepackage{multirow}

\begin{document}
\title{Algebraic Gapped Phases: from Modules to Coideals}

\author{Shadi Ali Ahmad}
 \email{shadiraliahmad@gmail.com}
 \affiliation{Center for Cosmology and Particle Physics,
New York University,
New York, NY 10003, USA}
\author{Marc S.~Klinger}
 \email{klingerm@caltech.edu}
\affiliation{
 Walter Burke Institute for Theoretical Physics, California Institute of Technology, Pasadena, CA 91125
}


\begin{abstract}
We establish a correspondence between finite-index, finite-depth $C^*$-algebra inclusions and gapped phases of generalized $1$-categorical symmetries. For each inclusion $B\subset A$, the subalgebra $B$ determines a coideal $I$ of a weak Hopf algebra reconstructed from the inclusion's bimodule category. A single categorical gapped phase can yield distinct coideals, defining algebraic gapped phases distinguished by an entropic order parameter. We illustrate this structure through physically motivated examples including $\text{Vec}_{G}$ and $\text{Ising}$.
\end{abstract} 

\maketitle

\section{What is a symmetry?}

Symmetry is a guiding principle that allows us to organize our analysis of complex physical systems. Recent work has emphasized the many faces symmetry can take on, with an emphasis on its \emph{algebraic} and \emph{categorical} avatars \cite{AliAhmad:2025bnd}. 

In the algebraic approach, a symmetry is understood as a quantum system, encoded in an algebra of physical observables $A$, which is acted upon by a symmetry algebra, $H$. 
General symmetries need not be grouplike and may be entirely non-invertible. Such \emph{generalized symmetries} are encoded in quantum generalizations of groups called \emph{weak Hopf algebras} \cite{Bohm1999Weak-structure,Ostrik2003,Nikshych2004SemisimpleAlgebras}. 

A useful way of organizing these generalized symmetries is through the theory of algebraic inclusions \cite{Nill1998WeakTowers,Enock1996IrreducibleAlgebras,Kosaki1986ExtensionFactors,Longo1990IndexPolynomial}. To an inclusion of $C^*$ algebras, $B \subset A$, we can assign two quantities which characterize how $B$ sits inside of $A$. The first is called the \emph{index}, which measures the `relative size' of $B$ inside of $A$. The second is called the \emph{depth}, which will be the main subject of the present work.\footnote{A systematic introduction to algebraic inclusions can be found in Sec. \ref{supp:basic-sequence} and \ref{supp:finite-depth} of the Supplemental Material.}

In \cite{AliAhmad:2025bnd}, building upon seminal mathematical literature \cite{Nill1998WeakTowers}, it was explained that any inclusion of finite index and depth $2$, $B \subset A$, reconstructs two dual generalized symmetries. The larger algebra $A$ is acted upon by a weak Hopf algebra $H$ so that $B$ is realized as the $H$-invariant subalgebra, $B = A^H$. The smaller algebra $B$ is acted upon by the dual weak Hopf algebra $\hat{H}$ so that $A$ is obtained by appending to $B$ twisted sectors labeled by the elements of $\hat{H}$, $A = B \rtimes \hat{H}$. Generalized symmetries are then equivalent to inclusions of operator algebras
\beq
	B = A^H \subset A = B \rtimes \hat{H}. 
\eeq

On the other hand, in the categorical approach \cite{Cordova2024RepresentationSolitons}, we begin with a category $\mathcal{C}$ which encodes the structure of a symmetry through its charges, their fusion, and duality structure leading to the slogan:

\emph{Generalized symmetries} are encoded in \emph{multi-fusion} categories \cite{etingof2017fusioncategories}. 

The algebraic and categorical approaches to symmetry are intimately connected. Given a multi-fusion category $\mathcal{C}$, there exists a Morita equivalence class of weak Hopf algebras for which $\mathcal{C}$ is their category of representations \cite{BaiOnModels}. This equivalence class can be quantified concretely by choices of $\mathcal{C}$-module category, $\mathcal{M}_{0}$. Given a pair $(\mathcal{C},\mathcal{M}_{0})$ one can construct a weak Hopf algebra called the strip, $\textrm{Str}_{\mathcal{C}}(\mathcal{M}_{0})$, such that
\beq \label{Weak TK}
	\mathcal{C} = \textrm{Rep}\bigg(\widehat{\textrm{Str}_{\mathcal{C}}(\mathcal{M}_{0})}\bigg). 
\eeq

At the same time, given a finite index inclusion of algebras $B \subset A$, we can form a multi-fusion category called the \emph{bimodule category}\footnote{The reader is referred to Sec.~\ref{supp:basic-sequence} of the Supplemental Material for an introduction to the bimodule category.}, $\textrm{BM}(B \subset A)$. Given the correspondence between multi-fusion categories and weak Hopf algebras, we can identify $H$ as any weak Hopf algebra whose representation category is equivalent to $\textrm{BM}(B \subset A)$. 

With this being said, an important lesson is that the algebraic avatar of symmetry is somewhat more fine-grained than its categorical analog. This is well illustrated through the notion of the index. For an invariant inclusion, $A^H \subset A$, the index is bounded as \cite{AliAhmad:2025bnd}
\beq \label{index bound 1}
    \textrm{Ind}(A^H \subset A) \leq \textrm{dim}(H_t) |\textrm{BM}(A^H \subset A)|
\eeq
Here, $|\textrm{BM}(A^H \subset A)|$ is the total quantum dimension of the bimodule category and $\textrm{dim}(H_t)$ is the dimension of a special subalgebra of $H$, called the target subalgebra, coinciding with the rank of the associated module category $\mathcal{M}_{0}$ when $H$ is a strip algebra.\footnote{For an introduction to weak Hopf algebras, we refer the reader to Appendix C of \cite{AliAhmad:2025bnd}.} The algebraic inclusion is therefore capable of resolving more than just the base symmetry category. 

The preceding discussion was restricted to inclusions of depth $2$. Taking seriously the notion that generalized symmetries are  inclusions,  what kind of symmetry is described by an inclusion of arbitrary finite depth? 

Following \cite{NIKSHYCH2000113}, a finite index, finite depth inclusion is associated with a coideal subalgebra of a weak Hopf algebra. In the same sense as a depth $2$ inclusion can be read as the extension of an algebra $B$ by a complete weak Hopf algebra, a finite depth inclusion can be read as the extension of $B$ by a coideal subalgebra $I \subset H$.\footnote{We refer the reader to Sec.~\ref{supp:finite-depth} of the Supplemental Material for a proof of this statement.} Categorically \cite{VAINERMAN2020333}, coideal subalgebras of the strip algebra, $\textrm{Str}_{\mathcal{C}}(\mathcal{M}_0)$, are classified by an additional $\mathcal{C}$-module category $\mathcal{M}$, a generating object\footnote{An object $m \in \mathcal{M}$ is generating if, for each $f,g \in \mathcal{M}(a,b)$, there exists $h \in \mathcal{M}(m,a)$ such that $f \circ h \neq g \circ h$.} $m \in \mathcal{M}$, and a module functor $j : \mathcal{M} \to \mathcal{M}_{0}$ satisfying compatibility conditions with the base symmetry.\footnote{A brief introduction to the classification of coideals is provided in Sec.~\ref{supp:classification} of the Supplemental Material.} 

Consequently, generalized symmetries induced from inclusions of finite index and depth are identified with tuples $(\mathcal{C}, \mathcal{M}_{0},\mathcal{M},m, j)$ reconstructing inclusions
\beq \label{Sym triple}
	I_{\mathcal{C},\mathcal{M}_0}(\mathcal{M},m,j) \subset \textrm{Str}_{\mathcal{C}}(\mathcal{M}_{0}). 
\eeq
This inclusion can be understood as follows. The category $\mathcal{C}$ determines the base symmetry around which the remaining structure is built. A choice of $\mathcal{C}$-module category $\mathcal{M}_{0}$ defines an algebraic avatar $H$ of the base symmetry. Each $\mathcal{M}_0$-compatible\footnote{Algebraically, the pair $(\mathcal{M}, m)$ determines an $H$-module algebra which is guaranteed to be embedded only when a module functor $j : \mathcal{M} \to \mathcal{M}_{0}$ exists such that $j(m) \simeq q_{0} :=\oplus_{a \in \text{Irr}(\mathcal{M}_{0})} a$.} $\mathcal{C}$-module category $\mathcal{M}$ labels a \emph{categorical gapped phase}, or equivalently a gauging of the symmetry $\mathcal{C}$ \cite{ThorngrenWang2019,genkramwan2026,Fliss:2026ved}. Finally, within each categorical gapped phase, the choice of a distinguished generator $m \in \mathcal{M}$ realizes a \emph{algebraic gapped phase} which is a coideal subalgebra, $I \subset H$. 

Given a finite index and depth inclusion $B \subset A$ such that $A \simeq B \vee I_{\mathcal{C},\mathcal{M}_0}(\mathcal{M},m,j)$, the relative entropy between a state $\rho_A$ on $A$ and its projection to $B$ gives rise to an entropic order parameter $S(\rho_{A}|\rho_{B})$ bounded by the log of 
\beq \label{index bound 2}
    \text{Ind}(B \subset A) \leq \text{rk}(\mathcal{M}_0) \; |\mathcal{C}| \; c(\mathcal{M},m,j)^{-1}.
\eeq
This follows from the entropic certainty relation, as derived e.g. in Appendix E of \cite{AliAhmad:2025bnd}. In eqn. \eqref{index bound 2}, $c(\mathcal{M},m,j)$ is the index of the inclusion \eqref{Sym triple}. As such, algebraic gapped phases can be distinguished by entropic order parameters in analogy to \eqref{index bound 1}.

\begin{table}
\centering
\renewcommand{\arraystretch}{1.4}
\begin{tabular}{|p{0.44\columnwidth}|p{0.44\columnwidth}|}
\hline
\centering Multi-Fusion Category $\mathcal{C}$
&
\centering Base Symmetry
\tabularnewline
\hline
\centering $\mathcal{C}$-Module Category $\mathcal{M}_0$
&
\centering Algebraic Realization $\operatorname{Str}_{\mathcal{C}}(\mathcal{M}_0)$
\tabularnewline
\hline
\centering $\mathcal{M}_0$-compatible indecomposable $\mathcal{C}$-Module Category $\mathcal{M}$
&
\centering Categorical Gapped Phase
\tabularnewline
\hline
\centering $\mathcal{M}$-Generating Object $m$
&
\centering Algebraic Gapped Phase
$I_{\mathcal{C},\mathcal{M}_0}(\mathcal{M},m,j)
\subset \operatorname{Str}_{\mathcal{C}}(\mathcal{M}_0)$
\tabularnewline
\hline
\end{tabular}
\end{table}

\[\label{fig:1}
\begin{tikzcd}[row sep=2em, column sep=1em]
& \mathcal C \arrow[dl] \arrow[dr] & \\
(\mathcal M_0,q_0)\arrow[d]
& &
(\mathcal M,m)\arrow[ll,"j"']\arrow[d]\\
H & & I_{\mathcal{C}, \mathcal{M}_{0}}(\mathcal{M},m,j)\arrow[ll,hook]
\end{tikzcd}
\]

To illustrate the usefulness of the symmetry classification $(\mathcal{C},\mathcal{M}_0, \mathcal{M},m,j)$, we will now describe a series of physical examples. Each example will highlight a different piece of the classification. 

To begin, we consider categorical symmetries whose only module categories are themselves. Such categories are referred to as \emph{torsion-free}~\cite{AranoDeCommer2019, Chen_2024}, and this class includes both the well-known Fibonacci and Ising categories. Torsion-free categories have a unique algebraic avatar, $\textrm{Str}_{\mathcal{C}}(\mathcal{C})$, and admit only one categorical gapped phase, $ \mathcal{M} = \mathcal{C} = \mathcal{M}_{0}$. Nevertheless, the algebraic picture reveals multiple coideal subalgebras of $\textrm{Str}_{\mathcal{C}}(\mathcal{C})$, which describe various algebraic gapped phases, gaugable sub-symmetries, and intermediate inclusions of arbitrary finite depth. This example therefore highlights the role of the generator $m \in \mathcal{M}$. 

Next, we consider the category $\text{Rep}(H_{8})$ associated with the Kac-Paljutkin Hopf algebra $H_8$~\cite{KacPaljutkin1966,Thorngren:2021yso, Choi:2023xjw, Choi:2023lu}, which is useful for illustrating the role of module categories $\mathcal{M}$ in determining coideal subalgebras. Every indecomposible module category arises from a coideal subalgebra of $H_8$~\cite{EtingofKinserWalton2019}. The algebra $H_8$ is itself realized as a strip of $\textrm{Rep}(H_8)$ with respect to the trivial module $\mathcal{M}_0 = \text{Vec}$. The module category $\text{Vec}$ fails to construct any non-trivial coideals. Nevertheless, the remaining indecomposible modules of $\text{Rep}(H_8)$  foliate out its phase diagram. Moreover, two of the categorical gapped phases admit multiple non-trivial generating objects which in turn construct distinct algebraic gapped phases.\footnote{A related analysis of the categorical gapped phases of $H_8$ has appeared in \cite{Diatlyk:2023fwf,genkramwan2026}.}

Finally, we consider symmetry categories associated with finite groups, $\mathcal{C} = \text{Vec}_G$. Naively, one might expect that this category should give rise to an invertible algebraic symmetry. However, the category $\mathcal{C}$ possesses a variety of module categories, each of which gives rise to a different algebraic avatar of $\mathcal{C}$. Depending upon the choice of $\mathcal{M}_0$, the resulting algebra can be non-invertible and is generically a weak Hopf algebra. The possible module categories are known to classify $G$-symmetric gapped phases \cite{ostrik2006modulecategoriesdrinfelddouble,ThorngrenWang2019}. Unlike $\text{Rep}(H_{8})$, one choice of $\mathcal{M}_{0}$ is not sufficient in generating all the algebraic gapped phases thus placing all three $(\mathcal{M}_{0}, \mathcal{M}, m)$ in action. We conclude with a brief discussion on interesting extensions of our work. 

\section{Compatible Generating Objects are Algebraic Gapped Phases}

To highlight the role of the generating object in the tuple $(\mathcal{C},\mathcal{M}_0,\mathcal{M},m,j)$, we will first restrict our attention to \textit{torsion-free} categorical symmetries for which the only indecomposable module category is the regular one $\mathcal{M} = \mathcal{C} = \mathcal{M}_{0}$~\cite{AranoDeCommer2019, Chen_2024}. For non-trivial categorical symmetries, these will \textit{not} admit any Hopf algebraic realization since that would require $\mathcal{M}_{0} = \text{Vec}$. The algebraic representative in this case is $H_{\mathcal{C}} = \text{Str}_{\mathcal{C}}(\mathcal{C})$. We note that $H_{\mathcal{C}}$ can be realized as a trivial coideal subalgebra of itself with respect to the additive generating object $q = \bigoplus_{a \in \text{Irr}(\mathcal{C})}a$, e.g. $I_{\mathcal{C},\mathcal{C}}(\mathcal{C},q) = \text{Str}_{\mathcal{C}}(\mathcal{C})$. 

With this being said, the category $\mathcal{C}$ may still admit other non-trivial generating objects 
\begin{equation}
    m = \bigoplus_{a \in \text{Irr}(\mathcal{C})} k_{a} a,
\end{equation}
for some multiplicities $k_{a}$. For such an object to reconstruct a coideal in $H_{\mathcal{C}}$, it must be the case that $k_{a} \in \{0,1\}$ which can be seen from comparing the endomorphisms of $m$ and $q$. Thus, coideals are indexed by subsets of simple objects. Every module autofunctor $j: \mathcal{C} \to \mathcal{C}$ satisfies $j(X) \simeq X \otimes j(1)$, which means that it is determined by a single object $p:= j(1)$. For $(m,j)$ to give rise to a coideal, it must be the case that
\begin{equation}
    m \otimes p \simeq q. 
\end{equation}
In general, there can be multiple solutions to this equation which implies that even though we have one categorical phase $\mathcal{M} = \mathcal{C}$, the algebraic phases characterized by coideals can be many. These will all have to be Morita equivalent, and so should really be thought of as the different algebraic avatars of the same categorical phase.

The simplest example of a torsion-free category is $\mathcal{C} = \text{Fib}$, which possesses two simple objects $1$ and $\tau$ with fusion rules
\begin{equation}
    \tau^2 = 1 \oplus \tau.
\end{equation}
The weak Hopf algebra associated to this category is~\cite{Bohm_1996}
\beq
    \text{Str}_{\text{Fib}}(\text{Fib}) = H_{13} = M_2(\mathbb{C}) \oplus M_3(\mathbb{C})
\eeq
Despite only having one module category, there are still three possible generators $m$ with associated embeddings $p$
\begin{equation}
\begin{array}{c|c} \nonumber
m & p \\ \hline
\mathbf{1} & \mathbf{1}\oplus\tau \\
\tau & \tau \\
\mathbf{1}\oplus\tau & \mathbf{1}
\end{array}
\end{equation}
Each such generator leads to a coideal in $H_{13}$: 
\begin{table}[H]
\centering
\renewcommand{\arraystretch}{1.4}
\resizebox{\columnwidth}{!}{\begin{tabular}{|c|c|c|c|}
\hline
\shortstack{Base\\Symmetry}
& \shortstack{Algebraic\\Symmetry}
& \shortstack{Categorical\\Gapped Phase}
& \shortstack{Algebraic\\Gapped Phase} \\
\hline
\multirow{3}{*}{$\mathrm{Fib}$}
& \multirow{3}{*}{\shortstack{
$\mathrm{Str}_{\mathrm{Fib}}(\mathrm{Fib})$\\
$=H_{13}$}}
& \multirow{3}{*}{$\mathrm{Fib}$}
& $I_{\mathrm{Fib},\mathrm{Fib}}(\mathrm{Fib},1)
=\mathbb{C}^2$ \\
\cline{4-4}
&
&
& \shortstack{
$I_{\mathrm{Fib},\mathrm{Fib}}(\mathrm{Fib},\tau)$\\
$=M_2(\mathbb{C})\oplus\mathbb{C}$} \\
\cline{4-4}
&
&
& $I_{\mathrm{Fib},\mathrm{Fib}}(\mathrm{Fib},1\oplus\tau)
=H_{13}$ \\
\hline
\end{tabular}}
\end{table}

Another example of a torsion-free category is the Ising category $\mathcal{C} = \text{Is}$~\cite{drinfeld2010braidedfusioncategoriesi}, which has three simple objects $1$, $\sigma$, and $\psi$, with fusion rules
\begin{equation}
    \psi^2 = 1, \qquad \psi \sigma = \sigma = \sigma \psi, \qquad \sigma^2 = 1 + \psi.
\end{equation}
The weak Hopf algebra associated with this category is
\beq
    \text{Str}_{\text{Is}}(\text{Is}) = H_{34} = M_3(\mathbb{C}) \oplus M_3(\mathbb{C}) \oplus M_4(\mathbb{C}),
\eeq
corresponding to endomorphism spaces of the simple objects, whose dimensions are given by $3$, $3$, and $4$, respectively. Similarly, we can find the generators and embeddings
\begin{equation}
\begin{array}{c|c} \nonumber
m & p \\ \hline
\mathbf{1} & \mathbf{1}\oplus\psi\oplus\sigma \\
\sigma & \mathbf{1}\oplus\sigma,\ \psi\oplus\sigma \\
\mathbf{1}\oplus\sigma & \sigma \\
\mathbf{1}\oplus\psi\oplus\sigma & \mathbf{1},\psi
\end{array}
\end{equation}
The algebraic gapped phases of Ising can be enumerated as
\begin{table}[H]
\centering
\renewcommand{\arraystretch}{1.4}
\resizebox{\columnwidth}{!}{\begin{tabular}{|c|c|c|c|}
\hline
\shortstack{Base\\Symmetry}
& \shortstack{Algebraic\\Symmetry}
& \shortstack{Categorical\\Gapped Phase}
& \shortstack{Algebraic \\Gapped Phase} \\
\hline
\multirow{4}{*}{$\mathrm{Is}$}
& \multirow{4}{*}{\shortstack{$\mathrm{Str}_{\mathrm{Is}}(\mathrm{Is})$\\$=H_{34}$}}
& \multirow{4}{*}{$\mathrm{Is}$}
& $I_{\mathrm{Is},\mathrm{Is}}(\mathrm{Is},1)= \mathbb{C}^3$ \\
\cline{4-4}
&
&
& \shortstack{$I_{\mathrm{Is},\mathrm{Is}}(\mathrm{Is},\sigma)= I_6$} \\
\cline{4-4}
&
&
& $I_{\mathrm{Is},\mathrm{Is}}(\mathrm{Is},1 \oplus \sigma)= I_{17}$ \\
\cline{4-4}
&
&
& $I_{\mathrm{Is},\mathrm{Is}}(\mathrm{Is},1 \oplus \psi \oplus \sigma)= H_{34}$\\
\cline{4-4}
\hline
\end{tabular}}
\end{table}
For explicit Fibonacci coideals and the general classification framework, see Secs.~\ref{supp:fibonacci} and \ref{supp:classification} of the Supplemental Material. 

\section{Indecomposible Modules are Categorical Gapped Phases}

For our next example, we would like to emphasize the role of different indecomposable module categories $\mathcal{M}$ in classifying categorical gapped phases, distinguishing it from $\mathcal{M}_{0}$ which determines the algebraic symmetry. 

To explore these points, we will consider the base symmetry category $\mathcal{C} = \text{Rep}(H_{8})$ where $H_{8}$ is the Kac-Paljutkin Hopf algebra \cite{KacPaljutkin1966}. This categorical symmetry arises as a subcategory of $\text{Ising}^2$~\cite{ThorngrenWang2019}. It is of Tambara-Yamagami type for the group $\mathbb{Z}_{2} \times \mathbb{Z}_2$~\cite{TambaraYamagami1998}, with five simple objects $\{1,a,b,ab,\sigma\}$ and the following fusion rules
\begin{align}
    a^2=b^2&=\mathbf{1},\qquad ab=ba,\\
    a\sigma&=b\sigma=\sigma a=\sigma b=\sigma,\\
    \sigma^2&=\mathbf{1}\oplus a\oplus b\oplus ab.
\end{align}
Choosing $\mathcal{M}_{0} \simeq \text{Vec}$ reconstructs $H_{8}$, which is generated by two commuting grouplike elements $u^2 = 1 = v^2$ and an intertwiner $z u = vz, zv = uz$ satisfying $z^2 = \frac{1}{2} (1 + u + v - t)$ where $t = uv$. Conversely, choosing the regular category $\mathcal{M}_0 = \text{Rep}(H_8)$ instead of $\text{Vec}$ reconstructs a weak Hopf algebra. 

In general, a TY category is given by $\text{TY}(G,\chi,\tau)$ where $G$ is an Abelian group, $\chi: G \times G \rightarrow \mathbb{C}^{\times}$ is a bicharacter and $\tau^2 = \frac{1}{|G|}$. The indecomposable module categories of $\text{TY}(G,\chi,\tau)$ come in two types \cite{MeirMusicantov2012}. Type I module categories are induced from module categories of $\text{Vec}_G$. We will describe the module categories of $\text{Vec}_G$ in detail for general $G$ in the next section, but for now let us remark that these module categories are labeled by $(K,[\alpha])$ where $K \leq G$ is a subgroup and $[\alpha] \in H^2(K,U(1))$ is a two-cocycle. Type II module categories are indecomposable when restricted to $\text{Vec}_G$. In addition to $(K,[\alpha])$, type II modules are labeled by an involution\footnote{Here, 
\beq
    K_{\perp} = \{g \in G \; | \; \chi(g,k) = 1, \; \forall k \in K\}. 
\eeq} $s: K/K_{\perp} \rightarrow K/K_{\perp}$ and a function $\nu: K \rightarrow \mathbb{C}^{\times}$ such that
\beq
    \delta \nu(k_1,k_2) = \frac{\alpha(k_1,k_2)}{\alpha(s(k_2),s(k_1))}. 
\eeq

For the case of $\text{Rep}(H_8)$ one finds six total indecomposable module categories~\cite{DavidThiery2011,EtingofKinserWalton2019,Diatlyk:2023fwf, genkramwan2026}. These are of the form\footnote{The non-trivial cohomology class and involution for $\mathbb{Z}_2^2$ are given by
\begin{flalign}
    &\psi\big((g_1^1, g_1^2),(g_2^1,g_2^2)\big) = (-1)^{g_1^1 g_2^2}, \nonumber \\
    &s(g_1,g_2) = (g_2,g_1). 
\end{flalign}}
\begin{table}[H]
\centering
\renewcommand{\arraystretch}{1.5}
\begin{tabular}{c|c}
\hline
Type & Module Categories \\
\hline
Type I &
$\begin{array}{c}
\mathcal{M}_{(\{1\},1)}\\
\mathcal{M}_{(\langle a\rangle,1)}\\
\mathcal{M}_{(\langle ab\rangle,1)}\\
\mathcal{M}_{(\mathbb{Z}_2^2,[\alpha])}
\end{array}$
\\
\hline
Type II &
$\begin{array}{c}
\mathcal{M}_{(\langle ab\rangle,1,\mathrm{id},1)}\\
\mathcal{M}_{(\mathbb{Z}_2^2,[\alpha],s,1)}
\end{array}$
\\
\hline
\end{tabular}
\end{table}

However, there are in fact eight \emph{algebraic} gapped phases, wherein two pairs are Morita equivalent \cite{DavidThiery2011}. The resulting phase diagram for $\text{Rep}(H_8)$ takes the form: 
\begin{table}[H]
\centering
\renewcommand{\arraystretch}{1.4}
\setlength{\tabcolsep}{4pt}
\resizebox{\columnwidth}{!}{
\begin{tabular}{|c|c|c|c|}
\hline
\shortstack{Base\\Symmetry}
& \shortstack{Algebraic\\Symmetry}
& \shortstack{Categorical\\Gapped Phase}
& \shortstack{Algebraic\\Gapped Phase} \\
\hline
\multirow{8}{*}{$\mathrm{Rep}(H_8)$}
& \multirow{8}{*}{\shortstack{
$\mathrm{Str}_{\mathrm{Rep}(H_8)}(\mathrm{Vec})$\\
$=H_8$}}
& $\mathcal{M}_{(\{1\},1)}$
& $I(\mathcal{M}_{(\{1\},1)},1)=\mathbb{C}$ \\
\cline{3-4}
&
&
$\mathcal{M}_{(\langle a\rangle,1)}$
& 
$I(\mathcal{M}_{(\langle a\rangle,1)},\sigma)=I_1$\\
\cline{4-4}
&
&
&
$I(\mathcal{M}_{(\langle a\rangle,1)},1\oplus a)=I_2$ \\
\cline{3-4}
&
&
$\mathcal{M}_{(\langle ab\rangle,1)}$
& $I(\mathcal{M}_{(\langle ab\rangle,1)},1\oplus ab)=I_0$ \\
\cline{3-4}
&
&
$\mathcal{M}_{(\mathbb{Z}_{2}^{2},[\alpha])}$
&
$I(\mathcal{M}_{(\mathbb{Z}_{2}^{2},[\alpha])},
\bigoplus_{g\in\mathbb{Z}_{2}^{2}}g) =J_0$ \\
\cline{3-4}
&
&
$\mathcal{M}_{(\langle ab\rangle,1,\mathrm{id},1)}$
& 
$I(\mathcal{M}_{(\langle ab\rangle,1,\mathrm{id},1)},
1\oplus ab\oplus\sigma,+) =J_+$ \\
\cline{4-4}
&
&
&
$I(\mathcal{M}_{(\langle ab\rangle,1,\mathrm{id},1)},
1\oplus ab\oplus\sigma,-) = J_-$ \\
\cline{3-4}
&
&
$\mathcal{M}_{(\mathbb{Z}_{2}^{2},[\alpha],s,1)}$
& \shortstack{
$I(\mathcal{M}_{(\mathbb{Z}_{2}^{2},[\alpha],s,1)},
\bigoplus_{g\in\mathbb{Z}_{2}^{2}}g\oplus2\sigma)$\\
$=H_8$} \\
\hline
\end{tabular}
}
\end{table}

The coideal subalgebras are constructed explicitly in Sec.~\ref{supp:h8-coideals} of the Supplemental Material. 

\section{The Phase Diagram for $\text{Vec}_G$-Symmetries}

Finally, we can consider the case $\mathcal{C} = \text{Vec}_{G}$ where $G$ is a finite group of order $|G|$. All of the features of the tuple $(\mathcal{C}, \mathcal{M}_0, \mathcal{M}, m, j)$ contribute to its phase diagram. In particular, different algebraic avatars of the $\text{Vec}_G$ symmetry are compatible with different sets of gapped phases, both categorically and algebraically. 

Indecomposable module categories of $\text{Vec}_G$ are classified by pairs $(L,[\alpha])$ where $L \leq G$ is a subgroup and $[\alpha] \in H^2(L,U(1))$ is a two-cocycle. The simple objects the module category $\mathcal{M}_{(L,[\alpha])}$ are points on the orbit $G/L$, while the cocycle specifies module associativity. Physically, we can interpret $L$ as the unbroken subgroup, whose index $[G:L]$ quantifies the number of vacua. The cohomology class $[\alpha]$ then encodes the symmetry protected topological order data for $L$ \cite{Schuch:2011niz, Chen:2011hnt}.

The simplest algebraic realization of $\text{Vec}_G$ is obtained by taking $\mathcal{M}_{0} = \text{Vec}$, in which case we find $\text{Str}_{\text{Vec}_G}(\text{Vec}) = \mathbb{C}G$. Viewed as a coideal of itself, $\mathbb{C}G$ is associated with the generating object $q_{0} = \mathbb{C}$. 
The coproduct of $\mathbb{C}G$ is diagonal $\Delta(g) = g \otimes g$ for all $g \in G$, which means that $\mathbb{C}G$ is `grouplike'. This immediately implies that all non-trivial coideals of $\mathbb{C} G$ arise from subgroups $L \leq G$, that is $\mathbb{C}L \subset \mathbb{C}G$. We emphasize that this identification makes no mention of the cocycle $[\alpha]$. In fact, for $\mathcal{M}_{(L,[\alpha])}$ to be compatible with $\text{Vec}$ it must be the case that $[\alpha]=0$. Thus, by restricting our attention to the simplest algebraic reconstruction of $\text{Vec}_G$, we have eliminated a large part of its phase diagram.

Alternatively, we can construct an algebraic representative for $\text{Vec}_G$ by choosing the regular module $\mathcal{M}_0 = \text{Vec}_G$. The generating object associated with $\text{Str}_{\text{Vec}_G}(\text{Vec}_G)$ is given by $\tilde{q}_{0} = \bigoplus_{g\in G} g$ whose hom-spaces are $|G|$-dimensional. An explicit basis for this algebra can be given by $c^{g}_{ab}$ with $g,a,b \in G$ satisfying 
\begin{align}
    c^{g}_{ab} c^{h}_{cd} &= c^{gh}_{cd} \delta_{a, hc} \delta_{b,hd}, \\
    \Delta(c^{g}_{ab}) &= \sum_{k \in G} c^{g}_{ak} \otimes c^{g}_{kb},\\
     (c^{g}_{ab})^{*} &= c^{g^{-1}}_{ga,gb}.
\end{align}
The coproduct of the identity is generically not $ 1 \otimes 1$, which means that this algebraic avatar of $\text{Vec}_G$ is a \textit{weak} Hopf algebra. 

Unlike $\mathbb{C}G$, the phase diagram of $\text{Str}_{\text{Vec}_G}(\text{Vec}_G)$ is sensitive to the cohomology class $[\alpha]$. For a module category $\mathcal{M}_{(L,[\alpha])}$ we can choose the generator $m = [L]$, which is stabilized by $L$. The sum of all objects in the phase, $r:= \bigoplus_{xL \in G/L} [xL]$, allows us to define a module functor
\begin{equation}
    j(-) = \underline{\text{Hom}}_{\mathcal{M}_{(L,[\alpha])}}(r,-) \in \text{Vec}_{G}. 
\end{equation}
Since $g \triangleright r = r$ for any $g \in G$, we find
\begin{equation}
    j(m)= \bigoplus_{g\in G} \text{dim} \text{Hom}_{\mathcal{M}_{L,\alpha}}(g \triangleright r, m) g = \bigoplus_{g \in G} g = \tilde{q}_{0}.
\end{equation}
This implies that any categorical phase $\mathcal{M}_{(L,[\alpha])}$ induces a compatible coideal
in the regular weak Hopf algebra $\text{Str}_{\text{Vec}_G}(\text{Vec}_G)$, even when $[\alpha]\neq 0$. 

This construction can be generalized to other generators $m_{\rm S} = \bigoplus_{s\in S} [sL]$ labeled by a subset $S \subseteq G/L$. Compatibility requires that there is another subset $T \subset G/L$ such that the group admits a factorization $G = S L T^{-1}$.  Defining $ U^{s',\ell,s}_{a}([\alpha])
    = \sum_{t \in T} \sum_{b \in L}
    \alpha(\ell,b)\,
    c^{s'\ell s^{-1}}_{a,sbt^{-1}}$, the resulting coideals are given explicitly by 
\begin{flalign}
    &I_{\text{Vec}_G,\text{Vec}_G}
    (\mathcal{M}_{(L,[\alpha])},m_S) \nonumber \\
    &= \text{span}
    \{U^{s',\ell,s}_{a}([\alpha])\}_{s,s'\in S,\,
    \ell\in L,\,a\in G}. \nonumber
\end{flalign}


The phase diagram for $\text{Vec}_G$ becomes 
\begin{table}[H]
\centering
\renewcommand{\arraystretch}{1.4}
\resizebox{\columnwidth}{!}{
\begin{tabular}{|c|c|c|c|}
\hline
\shortstack{Base\\Symmetry}
& \shortstack{Algebraic\\Symmetry}
& \shortstack{Categorical\\Gapped Phase}
& \shortstack{Algebraic\\Gapped Phase} \\
\hline
\multirow{2}{*}{$\mathrm{Vec}_G$}
& $\mathrm{Str}_{\mathrm{Vec}_G}(\mathrm{Vec})=\mathbb{C}G$
& $\mathcal{M}_{(L,0)}$
& $\mathbb{C}L$ \\
\cline{2-4}
&
$\mathrm{Str}_{\mathrm{Vec}_G}(\mathrm{Vec}_G)$
& $\mathcal{M}_{(L,[\alpha])}$
& $I_{\mathrm{Vec}_G,\mathrm{Vec}_G}(\mathcal{M}_{(L,[\alpha])},m_{S})$ \\
\hline
\end{tabular}}
\end{table}
The accessibility of categorical phases is determined by the algebraic realization of the base categorical symmetry.

\section{Looking Forward}

In this letter, we have explained how the phase diagram for multi-fusion categorical symmetries can be drawn out from inclusions of operator algebras. This provides a satisfying physical interpretation for finite index, finite depth inclusions as algebraic avatars for gapped phases. There are three interesting avenues to explore branching from our work here:
\begin{enumerate}
    \item What happens when we relax the finiteness conditions on index and depth? For finite index, infinite depth, these will describe compact symmetries with an infinite number of irreducible representations such as $SO(3)$~\cite{Banica1999Generic}. Allowing for infinite index places us in the realm of non-compact symmetries which can either be locally compact and thus correspond to locally compact quantum group(oids)~\cite{KustermansVaes2003}, or not locally-compact and thus understood as measured quantum groupoids~\cite{lesieur2004measuredquantumgroupoids,Enock2008}. It would be interesting to understand the representation categories and modules associated with these continuous symmetry algebras.
    \item Similarly, finite index algebraic inclusions immediately single out semisimple symmetries. The present framework will necessarily be modified in the case of non-semisimple symmetries such as Sweedler's Hopf algebra $H_{4}$~\cite{Sweedler69, Delcamp:2024wiv}. The phases of $\text{Rep}(H_{4})$ turn out to be continuously labeled despite being a finite-dimensional symmetry~\cite{etingof2003finitetensorcategories}, and it is not immediately clear how to describe these non-unitary symmetries algebraically. 
    \item Finally, what can we learn about algebras from categorical symmetries? Algebraic inclusions describe symmetries encoded in $1$-categories. It would be interesting to explore what a `higher inclusion' might mean in correspondence with higher categorical symmetries. 
\end{enumerate} 

\section*{Acknowledgements}

The authors would like to thank Sulaiman Alvi, Arkya Chatterjee, Ho Tat Lam, Nima Lashkari, and Yifan Wang for fruitful discussions. The work of M.S.K. was supported by the Heising-Simons foundation ``Observable Signatures of Quantum Gravity" collaboration and the Walter Burke Institute for Theoretical Physics. This material is also based upon work supported by the U.S. Department of Energy, Office of Science, Office of High Energy Physics, under Award Number DE-SC0011632.

\bibliographystyle{apsrev4-2}

\bibliography{symbreak}

\clearpage
\onecolumngrid

\begin{center}
{\large\bfseries Supplemental Material}
\end{center}

\setcounter{secnumdepth}{2}
\setcounter{section}{0}
\setcounter{equation}{0}
\setcounter{figure}{0}
\setcounter{table}{0}

\renewcommand{\thesection}{S\Roman{section}}
\renewcommand{\theequation}{S\arabic{equation}}
\renewcommand{\thefigure}{S\arabic{figure}}
\renewcommand{\thetable}{S\arabic{table}}

\section{The Basic Sequence and the Bimodule Category} \label{supp:basic-sequence}

Let $B \subset A$ be an inclusion of $C^*$ algebras admitting a conditional expectation\footnote{Recall that a conditional expectation is a completely positive, unital map from an algebra to a subalgebra which is homogeneous in the sense that $E(b_1 a b_2) = b_1 E(a) b_2$ for each $b_1,b_2 \in B, a \in A$.} $E: A \rightarrow B$. A quasi-basis for this inclusion is a collection $\{u_i,v_i\}_{i \in \mathcal{I}} \subset A$ such that any element $a \in A$ can be decomposed as
\beq
    a = \sum_{i \in \mathcal{I}} u_i E(v_i a) = \sum_{i \in \mathcal{I}} E(a u_i) v_i.
\eeq
The index of the inclusion is the operator
\beq
    \text{Ind}(B \subset A) = \text{Ind}(E) = \sum_{i \in \mathcal{I}} u_i v_i
\eeq
which is generically contained in the center of $A$, $Z(A)$ \cite{Watatani}. 

The basic extension \cite{Jones1983,Enock1996IrreducibleAlgebras,Kosaki1986ExtensionFactors,Nill1998WeakTowers} of the inclusion $B \subset A = A_0$, $A_1$, is obtained by appending to $A_0$ a projection $e_0$ which implements the conditional expectation $E = E_0$ as
\beq
	e_0 \; a_0 \; e_0 = E_0(a_0) \; e_0. 
\eeq
The resulting inclusion $A_0 \subset A_1 = A_0 \vee \{e_0\}$ then admits a conditional expectation $E_1: A_1 \rightarrow A_0$ which is Kosaki dual to $E_0$ \cite{Kosaki1986ExtensionFactors}. From this conditional expectation, we can form a projection $e_1$ satisfying 
\beq
	e_1 \; a_1 \; e_1 = E_1(a_1) \; e_1
\eeq
and thus an inclusion $A_1 \subset A_2 = A_1 \vee \{e_1\}$. Iterating this process we obtain collection of nested inclusions called the \emph{basic sequence} \cite{Jones1983,Enock1996IrreducibleAlgebras,Kosaki1986ExtensionFactors,Nill1998WeakTowers}:
\beq
	B \subset A_0 \subset A_1 \subset ... 
\eeq 

Each algebra $A_i$ admits left and right representations of $B$ and $A$ by inclusion and thus can be completed to $A-B$, $B-A$, $A-A$, and $B-B$ bimodules. There is a natural tensor product operation on bimodules called \emph{Connes' fusion} \cite{Enock1996IrreducibleAlgebras}. Given bimodules ${}_A \mathscr{H}_B$ and ${}_B \mathscr{K}_C$, the Connes fusion ${}_A (\mathscr{H} \otimes_B \mathscr{K})_C$ is based on the vector space $\mathscr{H} \otimes \mathscr{K}/\sim$ where the equivalence relation implements
\beq
	hb \otimes k \sim h \otimes bk.
\eeq
Here, we have denoted the right representation of $B$ on $\mathscr{H}$ as $h \in \mathscr{H} \mapsto hb \in \mathscr{H}$ and the left representation of $B$ on $\mathscr{K}$ as $k \in \mathscr{K} \mapsto bk \in \mathscr{K}$. There is also a natural duality operation on bimodules induced from adjoint. 

The collection of bimodules generated by the algebras of the basic sequence under Connes fusion and adjoint constructs a multi-fusion category called the bimodule category, $\textrm{BM}(B \subset A)$. 

\section{Structure Theorem for Finite Index, Finite Depth Inclusions} \label{supp:finite-depth}

In this section, we briefly review the structure theorem for finite index, finite depth inclusions as described in \cite{NIKSHYCH2000113}. We show that any algebra $A$ intermediate to a crossed product, e.g. $B \subset A \subset B \rtimes H$, is of the form $A = B \vee I$ for $I \subset H$ a coideal subalgebra. By definition, given a finite depth inclusion $B \subset A$, the algebra $A$ is intermediate to a crossed product $B \rtimes H$. Combining these observations, we conclude that any finite index, finite depth inclusion $B \subset A$ has $A = B \vee I$ for $I \subset H$. 

Let $(B,H,\rho)$ be a weak Hopf covariant system. That is, $B$ is a $C^*$ algebra and $H$ is a weak Hopf algebra acting on $B$ via $\rho: H \otimes B \rightarrow B$ which we will denote by $\rho(h \otimes b) = \rho_h(b)$. The action $\rho$ is compatible with the weak Hopf axioms such that\footnote{For a review of weak Hopf algebras, we refer the reader to Appendix C of \cite{AliAhmad:2025bnd}. The notation
\beq
	\Gamma(h) = h_{(1)} \otimes h_{(2)}
\eeq
is a common shorthand for the coproduct in which there is an implied summation over terms.}
\begin{flalign}
	&\rho_{h_1} \circ \rho_{h_2} = \rho_{h_1 h_2}, \; \rho_{\op{1}_H} = \textrm{id}_B, \; \rho_h(b_1 b_2) = \rho_{h_{(1)}}(b_1) \rho_{h_{(2)}}(b_2), \nonumber \\
	&\big(\rho_h(b)\big)^* = \rho_{S(h^*)}(b^*), \; \rho_h(\op{1}_B) = \rho_{\epsilon_t(h)}(\op{1}_B). 
\end{flalign}
The crossed product $B \rtimes H$ is based on the vector space $(B \times H)/\sim$ with equivalence relation
\beq
	(b \rho_{h_t}(\op{1}_B),h) \sim (a, h_t h), \; \forall h_t \in H_t. 
\eeq
This is related to the fact that the target counital subalgebra is morally embedded into the system $B$ as the subalgebra $B_t = \rho_{H_t}(\op{1}_B)$ and thus must be quotiented to avoid double counting upon gluing the algebras $B$ and $H$ together. Letting $b \times_{\rho} h$ denote a representative of the equivalence class of $(b,h)$ the algebraic structure of the crossed product is given by
\begin{flalign} \label{Alg Rel CP}
	&(b \times_{\rho} h)(b' \times_{\rho} h') = b \rho_{h_{(1)}}(b') \times_{\rho} h_{(2)} h', \nonumber \\
    &(b \times_{\rho} h)^* = \rho_{h_{(1)}^*}(b^*) \times_{\rho} h_{(2)}^*. 
\end{flalign}
A useful way to understand the algebra $B \rtimes H$ is as the algebraic union of a pair of embeddings
\begin{flalign}
	&b \in B \mapsto \pi_{\rho}(b) = b \times_{\rho} \op{1}_H, \; h \in H \mapsto \lambda_{\rho}(h) = \op{1}_B \times_{\rho} h, \nonumber \\
    &B \times_{\rho} H = \pi_{\rho}(B) \vee \lambda_{\rho}(H).  
\end{flalign}

Now, suppose that $A$ is intermediate to the inclusion $B \subset B \rtimes H$ such that\footnote{Without loss of generality, we will assume $H$ acts on $B$ in a properly outer fashion.}
\beq
	B \subset A \subset B \rtimes H. 
\eeq
Since $A$ contains $B$ and is contained by $B \rtimes H$, it must be of the form
\beq
	A \simeq \pi_{\rho}(B) \vee \lambda_{\rho}(I)
\eeq
for $I \subset H$. Since $A$ is a unital, $*$-algebra, $I$ must be a unital $*$-subalgebra of $H$. By the equivalence $B_t \sim H_t$ we also conclude that the target subalgebra is contained in this subalgebra, $H_t \subset I$. The inclusion $B \subset B \rtimes H$ admits a finite index conditional expectation $E_0: B \rtimes H \rightarrow B$, which implies the existence of a conditional expectation $E: B \rtimes H \rightarrow A$. Consider the operator
\beq
	E\big(\lambda_{\rho}(i) \pi_{\rho}(b)\big), \qquad i \in I, b \in B. 
\eeq
Since $\lambda_{\rho}(i) \pi_{\rho}(b) \in A$ it will be preserved under the conditional expectation meaning we can write
\begin{flalign} \label{Coideal 1}
	E\big(\lambda_{\rho}(i) \pi_{\rho}(b) \big) &= \lambda_{\rho}(i) \pi_{\rho}(b) \nonumber \\
    &= \pi_{\rho} \circ \rho_{i_{(1)}}(b) \lambda_{\rho}(i_{(2)}),
\end{flalign}
where we have used \eqref{Alg Rel CP} to reach the final equality. On the other hand we could first use \eqref{Alg Rel CP} to write
\begin{flalign} \label{Coideal 2}
	E\big(\lambda_{\rho}(i) \pi_{\rho}(b) \big) &= E\big(\pi_{\rho} \circ \rho_{i_{(1)}}(b) \lambda_{\rho}(i_{(2)})\big) \nonumber \\
    &= \pi_{\rho} \circ \rho_{i_{(1)}}(b) E\big( \lambda_{\rho}(i_{(2)})\big),
\end{flalign}
where we have only pulled the first factor outside the conditional expectation since, a priori, we cannot conclude $i_{(2)} \in I$. However, by equating \eqref{Coideal 1} and \eqref{Coideal 2} we see this must be the case, and thus
\beq
	\Gamma(i) \in H \otimes I. 
\eeq
This implies that $I \subset H$ is a coideal subalgebra. Thus, any algebra intermediate to a crossed product takes the form
\beq \label{Int Incl Co}
	A = \pi_{\rho}(B) \vee \lambda_{\rho}(I), \qquad I \subset H \text{ coideal}. 
\eeq

There are many different ways of introducing the depth of an inclusion \cite{NikshychVainerman2000Galois}. For our purposes, we take the following definition: An inclusion $B \subset A$ is said to have depth $k$ if the inclusions $B \subset A_{n}$, for $A_n$ the basic extensions of $A$, is of depth $2$ for all $n \geq k-2$. This definition follows from the observation that the depth of the inclusion $B \subset A_n$ either decreases or remains the same as $n$ increases along the basic sequence \cite{NikshychVainerman2000Galois}. The minimal depth is equal to $2$ and thus, for any finite depth inclusion, there will always reach a point where the inclusion of the original algebra into the $n^{th}$ basic extension saturates a depth of $2$. 

Of course, this implies that the original inclusion $B \subset A$ will always be intermediate to an inclusion of depth $2$ e.g. 
\beq
	B \subset A \subset A_{k-2}. 
\eeq	
As described in the introduction, the depth $2$ inclusion $B \subset A_{k-2}$ can be realized as a crossed product $A_{k-2} = B \rtimes H$ for $H$ a weak Hopf algebra whose dual reconstructs the bimodule category $\textrm{BM}(B \subset A_{k-2})$,
\beq
	\textrm{BM}(B \subset A_{k-2}) = \textrm{Rep}(\hat{H}). 
\eeq
The algebra $A$ is therefore intermediate to this crossed product
\beq \label{Int to CP}
	B \subset A \subset B \rtimes H,
\eeq
and by our first argument can be realized in the form \eqref{Int Incl Co}. 

In summary, we have the following statement: Given a finite index, finite depth inclusion $B \subset A$, there exists a weak Hopf algebra action $\rho: H \otimes B \rightarrow B$ such that
\beq
	A = \pi_{\rho}(B) \vee \lambda_{\rho}(I)
\eeq
for $I \subset H$ a coideal subalgebra. This reproduces the more well known statement in the case that the inclusion is of depth $2$ \cite{Nill1998WeakTowers}. 

Since \eqref{Int to CP} appears as part of the basic sequence for the inclusion $B \subset A$, there will exist conditional expectations $E: A \rightarrow B$, $E_1: B \rtimes H \rightarrow A$ and $E_2: B \rtimes H \rightarrow B$ such that $E_2 = E \circ E_1$. By multiplicativity of the index, this implies that the index of $B \subset A$ is given by
\beq
    \text{Ind}(E_2) = \text{Ind}(E) \text{Ind}(E_1) \iff \text{Ind}(E) = \text{Ind}(E_2) \text{Ind}(E_1)^{-1}. 
\eeq
The index $\text{Ind}(E_2)$ is that of the Haar conditional expectation for a crossed product as derived in \cite{AliAhmad:2025bnd} and quoted in eqn. \eqref{index bound 1}. The index $\text{Ind}(E_1)$ can be deduced from considering the inclusion $I \subset H$, and in this sense is sensitive to the particular coideal that is reconstructed.

\section{Classification of Coideal Subalgebras} \label{supp:classification}
In this section, we will review the classification of weak coideals of $C^*$ weak Hopf algebras in the general case and apply it to Tambara-Yamagami categories, following Ref.~\cite{Vainerman2019}. These include two examples presented in the main text, namely the Ising and the Ising square category. Since Fibonacci is not a Tambara-Yamagami category, we work out the coideals separately at the end.
\subsection{Weak coideals and module categories} \label{supp:weak-coideals}

Let $\mathcal{C}$ be unitary multi-fusion category. Given a module category $\mathcal{M}_0$ we obtain a weak fiber functor
\beq \label{Weak Fiber}
    \mathcal{H}: \mathcal{C} \rightarrow \text{Bimod}(R_H), \qquad \mathscr{H}_x := \mathcal{H}(x) = \bigoplus_{M,M' \in \text{Irr}\mathcal{M}_0} \mathcal{M}_0(M', x \triangleright M).
\eeq
Here, $\triangleright$ is the action of $\mathcal{C}$ on $\mathcal{M}_0$, $\mathcal{M}_0(M,N)$ is the hom-space for objects $M,N \in \mathcal{M}_0$, and we have defined the algebra $R_H := \mathscr{H}_1$. By extension, we can define a weak Hopf algebra
\beq \label{PW Hopf}
    \text{Str}_{\mathcal{C}}(\mathcal{M}_0) = \bigoplus_{x \in \text{Irr} \mathcal{C}} \mathscr{H}_x \otimes \mathscr{H}_x^*,
\eeq
with the property that $\mathcal{C} = \text{Rep}(\widehat{\text{Str}_{\mathcal{C}}(\mathcal{M}_0)})$. One can read \eqref{PW Hopf} as analogous to the Peter-Weyl decomposition of a group algebra, which it reproduces in the case $\mathcal{C} = \text{Rep}(G)$ and $\mathcal{M}_0 = \text{Vec}$. For brevity, we will refer to the algebra \eqref{PW Hopf} simply by $H$ in this section. 

The study of the category of representations lends itself to the study of associated module categories $\mathcal{M}$~\cite{Ostrik2003}. On the algebraic side, a module category should correspond to a $C^{*}$ algebra $A$ coacted on by $H$, that is a pair $(A, \mathfrak{a})$ where $\mathfrak{a}: A \to A \otimes H$ is the coaction. Indeed, such a pair reconstructs $(\mathcal{M}, m)$ where $\mathcal{M}$ is a module category and $m \in \mathcal{M}$ is a generating object. We recall that a generator is a distinguished object of $\mathcal{M}$ such that every simple object of $\mathcal{M}$ appears as a summand of $x \triangleright m$ where $x \in \mathcal{C}$ and we again use $\triangleright$ to denote the module action of $\mathcal{C}$ now on $\mathcal{M}$. 

Let $(\mathcal{M},m)$ be such a pair. Associated with $m$ is the finite-dimensional $C^*$ algebra $R_m=\mathcal{M}(m,m)$. Via the action $\triangleright$, each object $x \in \mathcal{C}$ induces an $x \triangleright m \in \mathcal{M}$. We can then define, for each $x \in \mathcal{C}$, the hom-space
\begin{equation}
    \mathcal{F}_{m}(x) := \mathcal{M}(m, x \triangleright m),
\end{equation}
which naturally inherits the structure of a $R_{m}$-bimodule through pre- and post-composition of homs. Consequently, we see that the action of $\mathcal{C}$ on its module category has provided us with a functor 
\begin{equation} \label{Gap Functor}
    \mathcal{F}_{m} : \mathcal{C} \to \text{Bimod}(R_{m}).
\end{equation}
In particular, $\mathcal{F}_{m}(\mathbf{1}) = R_{m}$. 

As the functor \eqref{Weak Fiber} was used to construct an algebraic avatar for the complete category $\mathcal{C}$, the functor \eqref{Gap Functor} can also be used to reconstruct an algebra. Provided these two functors are compatible, the resulting algebra will be a coideal of the strip algebra \eqref{PW Hopf}. In particular, we require the existence of an embedding
\beq \label{Embedding condition}
    j_x: \mathcal{F}_m(x) \hookrightarrow \mathscr{H}_x, \qquad \mathscr{X}_x := j_x\big(\mathcal{F}_m(x)\big)
\eeq
for each $x \in \mathcal{C}$. More technically, $j$ defines a module functor between $\mathcal{M}$ and $\mathcal{M}_0$. Given the existence of such a $j$, we have a candidate algebra
\beq
    I := \bigoplus_{x \in \text{Irr}\mathcal{C}} \mathscr{X}_x \otimes \mathscr{H}_x^*.
\eeq
By \eqref{Embedding condition}, $I \subset H$ is a subspace. Provided both the conjugation and multiplication on $H$ can be passed into $I$ this subspace becomes a \emph{weak} coideal. In practice, there can be multiple choices of embeddings for a fixed pair $(\mathcal{M}, m)$. These yield equivariantly isomorphic weak coideals, see Lemma $3.3(d)$ of Ref.\cite{Vainerman2019}. Thus, in detail, for each tuple $(\mathcal{C},\mathcal{M}_0,\mathcal{M},m,j)$ we obtain a coideal subalgebra inclusion:
\begin{flalign}
    I_{\mathcal{C},\mathcal{M}_0}(\mathcal{M},m,&j) = \bigoplus_{M,M' \in \text{Irr}\mathcal{M}_0, x \in \text{Irr}\mathcal{C}} j_x\big(\mathcal{M}(m,x \triangleright m)\big) \otimes \mathcal{M}_0(M', x \triangleright M)^* \nonumber \\
    &\subset \bigoplus_{N,N',M,M' \in \text{Irr}\mathcal{M}_0, x \in \text{Irr}\mathcal{C}} \mathcal{M}_0(N', x \triangleright N) \otimes \mathcal{M}_0(M', x \triangleright M)^* = \text{Str}_{\mathcal{C}}(\mathcal{M}_0), 
\end{flalign}
This provides the general form for the algebraic gapped phases described in the main text. 

To differentiate weak coideals from strict coideals, suppose that $\mathscr{H}_0 = \bigoplus_{x \in \text{Irr}\mathcal{C}} \mathbb{C} v^{0}_{x} \simeq \mathbb{C}^{|\text{Irr}\mathcal{C}|}$. By the fact that $\mathscr{X}_{0} \subset \mathscr{H}_{0}$, we must have 
\begin{equation}
    \mathscr{X}_{0} = \text{span}\{v^{0}_{\Gamma_{1}}, ..,v^{0}_{\Gamma_{k_{0}}}\},
\end{equation}
where $\Gamma_{k_{i}}$ is a disjoint subset of $\text{Irr}\mathcal{C}$. Its unit is $v^{0}_{\Gamma}$ for $\Gamma = \bigcup_{i} \Gamma_{i}$, so that the unit of the weak coideal is
\begin{equation}
    1_{I} = v^{0}_{\Gamma} \otimes \overline{ v_{\text{Irr}\mathcal{C}}^{0}}.
\end{equation}
The unit of the weak Hopf algebra itself is instead $1_{H} = v^{0}_{\text{Irr}\mathcal{C}} \otimes \overline{v_{\text{Irr}\mathcal{C}}^{0}}$, so that the weak coideal is a coideal only if $\Gamma = \text{Irr}\mathcal{C}$. 

A weak coideal is indecomposable if it cannot be
expressed as a direct sum of two nontrivial algebras. Equivalently,
\begin{equation}
    Z(I)\cap I^{\Delta}=\mathbb{C}1_I,
\end{equation}
where $I^{\Delta}$ denotes the invariant subalgebra. This corresponds to the indecomposability of the
associated module category $\mathcal{M}$.

In summary, the general classification of coideals consists of the following steps:
\begin{enumerate}
    \item Identify an algebraic representative of the $\mathcal{C}$-categorical symmetry by choosing a strip algebra $\text{Str}_{\mathcal{C}}(\mathcal{M}_0)$.
    \item Classify the indecomposable module categories of $\mathcal{C}$, $\mathcal{M}$.
    \item Consider multiplicity-free generators $m \in \mathcal{M}$ of the module categories. 
    \item For each generator, compute $\mathcal{F}_{m}(x)$ and check the compatibility of its embedding into $\mathscr{H}_{x}$ by constructing the embedding functor, $j: \mathcal{M} \rightarrow \mathcal{M}_0$.
    \item In the case of compatibility, construct the coideal by $I = \bigoplus_{x} j_x\big(\mathcal{F}_{m}(x)\big) \otimes \mathscr{H}_x^*$. 
\end{enumerate}

\subsection{Tambara-Yamagami categories} \label{supp:tambara-yamagami}
This classification can be performed completely in the case of a Tambara-Yamagami category $\text{TY}(G,\chi, \tau)$, where $G$ is a finite Abelian group, $\chi$ is a non-degenerate bicharacter $G \times G \to \mathbb{C}^{\times}$, and $\tau$ is a choice of branch $\tau = \pm |G|^{-1/2}$~\cite{TambaraYamagami1998}. The simple objects of $\text{TY}(G,\chi, \tau)$ are the group elements $g \in G$ and $\sigma$ satisfying
\begin{equation} \label{Fusion for TY}
    g\otimes h = g+h ,\qquad g\otimes \sigma = \sigma \otimes g = \sigma,\qquad \sigma \otimes \sigma = \oplus_{g \in G}g. 
\end{equation}
Note that these categories are $\mathbb{Z}_{2}$-graded 
\begin{equation}
    \text{TY}(G,\chi, \tau) \simeq  \mathcal{C}_{0} \oplus \mathcal{C}_{1}, \quad \mathcal{C}_{0} = \text{Vec}_{G},~\mathcal{C}_{1} = \langle \sigma\rangle.
\end{equation}
For any subgroup $K \leq G$, we define the complement
\begin{equation}
    K^{\perp} = \{ g \in G:~\chi(g,k) = 1,~\forall k \in K\}.
\end{equation}
Consider the orbits $G/K$ and $G/K^{\perp}$. Acting with $\sigma$ on one of them, say $G/K$, endows it with $K$-action through the bicharacter $\chi$. What stabilizes the resulting module? This is just the set of elements $g \in G$ such that $\chi(g,k) =1$ for any $k \in K$. This is nothing but $K^{\perp}$, so we see that $\sigma$ exchanges the two orbits $G/K$ and $G/K^{\perp}$. Thus, for each $K \leq G$ the category $\mathcal{M}_K$ generated by simple objects $G/K \sqcup G/K^{\perp}$ under the relations \eqref{Fusion for TY} admits an action of $\text{TY}(G,\chi,\tau)$. This module category can be further twisted by a cohomology class $[\alpha] \in H^2(K,\mathbb{C}^{\times})$ consistent with the bicharacter $\chi$ as in \cite{ThorngrenWang2019}. 

With the indecomposable module categories in hand, we can now move through the general classification scheme described above. The first step of the classification is solvable for TY categories~\cite{MeirMusicantov2012,Vainerman2019}. As mentioned, the irreducible objects of an indecomposable module category over $\text{TY}(G,\chi, \tau)$ are given by
\begin{equation}
    \text{Irr}(\mathcal{M}) = G/K \sqcup G/ K^{\perp}. 
\end{equation}
for some $K \leq G$. Note that we may have $K = K^{\perp}$ in principle, but Ref.~\cite{Vainerman2019} rules this out by showing that these never give rise to embeddable modules. One can think of $K$ as a choice of vacuum, and consider its orbit under $G$. The related states or boundary conditions are then of the form $M_{\lambda}$, labeled by elements $\lambda \in G/K$. The non-invertible $\sigma$ defect exchanges the two orbits, $G/K$ and $G/K^{\perp}$. A choice of generator is then given by
\begin{equation}
    m = \bigoplus_{\lambda \in Z_{0}} M_{\lambda} \oplus \bigoplus_{\mu \in Z_{1}} N_{\mu} ,
\end{equation}
where $Z_{0} \subset G/K$ and $Z_{1} \subset G/K^{\perp}$. Notice that $Z_0$ and $Z_1$ are arbitrary subsets of the corresponding quotient sets, rather than subgroups. They specify the irreducible objects retained in the generator $m$. In particular, the empty subset $Z_i=\varnothing$ corresponds to omitting an entire orbit from the generator, whereas a singleton $Z_i=\{\lambda\}$ retains one irreducible object. These two choices should not be conflated, even when $\lambda$ is the identity coset. 

For each symmetry defect $x \in G \sqcup \{\sigma\}$, we introduce the space
\beq
    X_x = \mathcal{M}(m,x \triangleright m).
\eeq
Provided the existence of a module functor $j$, this space is isomorphic to $\mathscr{X}_x$ as described in the general classification. To address compatibility, we can compute the dimensions of each $X_x$. The space $X_{g}$ counts the arrows between $g \to g+ \lambda$ that remain inside of the selected subset $Z_{0}$ and $Z_{1}$. Thus, the dimension is simply
\begin{equation}
    |X_{g}| = |Z_{0} \cap (g + Z_{0})| + |Z_{1} \cap (g + Z_{1})| . \label{xgdim}
\end{equation}
Since $\sigma$ can connect any element of $Z_{0}$ with any element of $Z_{1}$, and vice versa (recall $\sigma^2 = \oplus_{g} g$ and the action of the group $G$ is transitive on its orbits), the dimension of the space $X_{\sigma}$ is
\begin{equation}
    |X_{\sigma}| = 2 |Z_{0}| |Z_{1}|:= 2k_{\sigma}. 
\end{equation}

Let $|Z_{0}|=a$ and $|Z_{1}|=b$. The dimension of $X_{0}$ is $k_{0}= a+b$ per Eq.~\eqref{xgdim}. If $X_{\sigma} \neq 0$, the identity sector projection $v_{\sigma}^{0}$ can only appear by itself in $X_{0}$, leaving the $k_{0}-1$ to support at most one pair of $\sigma$-endpoint vectors. Thus, we have
\begin{equation}
    k_{\sigma} \leq k_{0} -1 \iff (a-1)(b-1) \leq 0. 
\end{equation}
Consequently, when both $a \neq 0$ and $b \neq 0$, we must have $a= 1$ or $b=1$, i.e. one of the subsets has to be a singleton. This is the important consequence of the embedding condition of a weak coideal. While the above only establishes necessity, sufficiency is established in Ref.~\cite{Vainerman2019}.

There are then two distinct physical cases:
\begin{enumerate}
    \item When $Z_{1} = \emptyset$ (or symmetrically, $Z_{0}  = \emptyset$), we must necessarily have that $X_{\sigma} =0$. In other words, the duality defect $\sigma$ can entertain no endpoints. The remaining non-trivial subset $Z_{0}$ (or symmetrically, $Z_{1}$) is then a subset of the quotient spaces, thereby reducing to a grouplike symmetry. Any subset of the group will give an indecomposable weak coideal. The corresponding isomorphism class admits a unital
    coideal representative if and only if $|Z_0|=1$. 
    \item When both $Z_{0}$ and $Z_{1}$ are non-empty, one of them has to be a singleton. Then, the partial symmetry is actually non-invertible since $X_{\sigma} \neq 0$ and the duality defect can end on lines. The allowed configurations are then of the form
    \begin{equation}
(Z,{\mu}),\qquad({\lambda},Z').
    \end{equation}
    for subsets $Z \subset G/K$ and $Z' \subset G / K^{\perp}$. These can only be genuine coideals if $Z$ or $Z'$ span the entire orbit. 
\end{enumerate}

Generators related by module autoequivalences give equivariantly isomorphic weak coideals. In particular,
the subsets $Z_0$ and $Z_1$ are classified modulo translations in the respective quotient groups, and, when $K=K^\perp$, modulo their exchange. In summary, the stabilizer $K$ gives the spontaneous symmetry breaking pattern while the subsets $Z_{0}$ and $Z_{1}$ parametrize the vacua on either side that one keeps, or equivalently that the remaining symmetry can act on. 

\subsection{Fibonacci} \label{supp:fibonacci}
We now turn to the Fibonacci category, which has as simple objects the set $\{1, \tau\}$ with $\tau^2 = 1 \oplus \tau$. A weak Hopf algebra whose representation category is Morita equivalent to the Fibonacci category is given by
\begin{equation}
    H_{13} = M_{2} \oplus M_{3},
\end{equation}
with matrix units $e_{0}^{ij}$ and $e_{1}^{ij}$ for $M_{2}$ and $M_{3}$ respectively. We largely follow the conventions in Ref.~\cite{Bohm_1996}.

Define the two elements
\begin{equation}
    p = e_{0}^{11} + e_{1}^{33},\qquad q = e_{0}^{22} + e_{1}^{11} + e_{1}^{22}.
\end{equation}
One can compute their coproduct
\begin{align}
    \Delta(p) &= p \otimes e_{0}^{11} + q \otimes e_{1}^{33},\\
    \Delta(q) &= q \otimes ( e_{0}^{22} + e_{1}^{22}) + p \otimes e_{1}^{11},
\end{align}
which means that $I_{2} := \text{span}\{p,q\} \simeq \mathbb{C}^{2}$ defines a coideal subalgebra.

Now, we can search for larger coideals. These will have to contain $I_{2}$ since it is just the source counital subalgebra. We define
\begin{equation}
    x = e_{0}^{12} + z e_{1}^{31} + z^2 e_{1}^{32}, \qquad r =  r=e_0^{22}+z^2e_1^{11}
    +z^3(e_1^{12}+e_1^{21})+z^4e_1^{22},
\end{equation}
where $z=\sqrt{\frac{\sqrt{5}-1}{2}}.$

First, observe that
\begin{equation}
    xp = 0=qx, \quad px = x=xq, \qquad xx^{*} = p, \quad x^{*}x = r. 
\end{equation}
Thus, the span of $\{p,q,x,x^* ,r\}$, which we will denote $I_{5}$, is at least a subalgebra. Computing the coproducts, we find
\begin{align}
    \Delta(x) &= x \otimes e_{0}^{12} + z x^{*} \otimes e_{1}^{31} + (z^{-2}r - q) \otimes e_{1}^{32}, \\
    \Delta(r) &= z^2 p \otimes e_{1}^{11} + q \otimes e_{1}^{22} + r \otimes (e_{0}^{22} -z^2 e_{1}^{22}) + z^{3} x \otimes e_{1}^{12} + z^{3} x^{*} \otimes e_{1}^{21}. 
\end{align}
Thus, $I_{5}$ is indeed a right coideal subalgebra. Notice that $s := q -r$ defines a mutually orthogonal projector to $\{p,r\}$ so that 
\begin{equation}
    I_{5} \simeq M_{2}(\mathbb{C}) \oplus \mathbb{C}
. \end{equation}
Finally, $H_{13}$ itself is trivially a coideal. The above three exhaust the isomorphism classes of indecomposable coideals, and we tabulate them below.

\[
\begin{array}{c|c|c}
\text{generator }M
&
(\dim X^1,\dim X^\tau)
&
\dim I
\\
\hline
1
&
(1,0)
&
2
\\[1mm]

\tau
&
(1,1)
&
5
\\[1mm]

1\oplus\tau
&
(2,3)
&
13
\end{array}
\]
Thus, we have found that
\begin{equation}
    I_{2} \subset I_{5} \subset H_{13}.
\end{equation}
\section{Coideals of $H_{8}$}\label{supp:h8-coideals}
In this section, we will verify that the tabulated coideals of $H_{8}$ are in fact coideals. Recall that the Kac-Paljutkin Hopf algebra is generated by $u,v,$ and $z$ satisfying
\begin{equation}
    u^2 = 1 = v^2, \quad zu = vz, \quad zv = u z, \quad z^2 = \frac{1}{2} ( 1 + u + v - uv).
\end{equation}
Let $t =uv$, then we can see that this is a central element 
\begin{equation}
zuv = vzu=vu z= uv z, \qquad tu = v = u t, 
\end{equation}
satisfying $t^2 = 1$. Since $u,v,$ and $t$ are group-like elements, their coproduct is diagonal
\begin{equation}
    \Delta(t) = t \otimes t = (u \otimes u) (v \otimes v)= \Delta(u) \Delta(v). 
\end{equation}
Then, we immediately get four coideals for free by forming subgroup Hopf subalgebras:
\begin{align}
    I_{1} = \text{span}\{1,v\}, \qquad I_{2} = \text{span}\{1,u\},\qquad I_{0} = \text{span}\{1,uv\}, \qquad J_{0} = \text{span}\{1,u,v,t\}. 
\end{align}
The first three are simply $\mathbb{C}\mathbb{Z}_{2}$ while the last one is $\mathbb{C} (\mathbb{Z}_{2} \times \mathbb{Z}_{2})$. 

The non-trivial coideals arise from a more complicated construction. Let us define
\begin{equation}
    w_{\pm} = \frac{1}{\sqrt{2}}( 1 \pm i v) z, \qquad p_{\pm} = \frac{1 \pm t}{2}. 
\end{equation}
The coideals will be given by
\begin{equation}
    J_{\pm}=\text{span}\{1,t,w_{\pm}, tw_{\pm}\}.
\end{equation}
Let us first check that these are closed under multiplication. The only thing in the way is $w_{\pm}^2$, which can be computed as follows
\begin{align}
    w_{\pm}^2 &= \frac{1}{2} \left(1 \pm i v \right) z \left(1 \pm i v \right) z,\\
    &= \frac{1}{2} \left(1 \pm i v \right)  \left(z \pm i zv \right) z,\\
    &= \frac{1}{2} \left(1 \pm i v \right)  \left(z \pm i uz \right) z,\\
    &= \frac{1}{2} \left(1 \pm i v \right)  \left(1\pm i u \right) z^2,\\
    &= \frac{1}{4} \left(1 - t \pm i (u+v) \right)   \left( 1 -t + u + v \right),\\
    &= \frac{1}{4} \left[ (1- t)^2 \pm i ( u+v)^2 \right], \\
    &= \frac{1}{2} \left[ 1 - t \pm i (1+t)\right] = p_{-} \pm i p_{+}. 
\end{align}
Thus, the two sets $J_{\pm}$ are closed under multiplication.

To show that they are proper coideals, we will need the coproduct of $z$
\begin{equation}
    \Delta(z) = \frac{1}{2} \left[1 \otimes 1 + v \otimes 1 + 1\otimes u - v \otimes u \right] (z\otimes z).
\end{equation}
Then, the coproduct of $w_{\pm}$ is
\begin{align}
    \Delta(w_{\pm}) &= \frac{1}{\sqrt{2}} \left[ \Delta(z) \pm i \Delta(v) \Delta(z)\right],\\
    &= \frac{1}{2\sqrt{2}} \left[ z\otimes ( z + uz \pm i vz \mp i t z) + vz \otimes (z - uz \pm i vz \pm i tz)\right], \\
    &= \frac{1}{2} \left[ (z + vz) \otimes w_{\pm} \pm i(vz - z) \otimes t w_{\pm}\right]. 
\end{align}
Moreover, $\Delta(t w_{\pm}) = (t\otimes t) \Delta(w_{\pm})$, so that
\begin{equation}
    \Delta(tw_{\pm}) = \frac{1}{2} \left[ (uvz + uz) \otimes tw_{\pm} \pm i (uz - uvz) \otimes w_{\pm}\right]. 
\end{equation}
This implies that $J_{\pm}$ are left coideals as the terms on the first tensor factor belong to $H_{8}$ while the ones on the right belong to $J_{\pm}$. They are also $*$-closed since $w_{\pm}$ are unitary elements
\begin{equation}
    w_\pm^*=w_\pm^{-1}
    =(p_-\mp ip_+)w_\pm,
\end{equation}
which concludes the proof. The relations between the different coideals can be visualized in the diagram
\[
\begin{tikzcd}[row sep=large,column sep=large]
& H_8
  \arrow[dl,dash]\arrow[d,dash]\arrow[dr,dash]
& \\
J_+ \arrow[dr,dash]
& J_0 \arrow[dl,dash]\arrow[d,dash]\arrow[dr,dash]
& J_- \arrow[dl,dash]\\
I_1 \arrow[dr,dash]
& I_0 \arrow[d,dash]
& I_2 \arrow[dl,dash]\\
& \mathbb C &
\end{tikzcd}
\]
which has also appeared in Ref.~\cite{DavidThiery2011}.

\end{document}